\documentclass[conference]{IEEEtran}
\IEEEoverridecommandlockouts

\usepackage[table]{xcolor}
\usepackage{xspace}
\usepackage{tikz}
\usetikzlibrary{arrows.meta, shapes}
\usetikzlibrary {shadows, positioning}
\usetikzlibrary{fit, backgrounds, calc}
\usetikzlibrary{fadings}
\usetikzlibrary{decorations.pathmorphing}

\usepackage{url}
\usepackage{cite}
\usepackage{amsmath,amssymb,amsfonts}

\usepackage{algorithm}
\usepackage{algpseudocode}
\usepackage{graphicx}
\usepackage{textcomp}
\usepackage{listings}
\usepackage{xcolor}
\usepackage{booktabs}
\usepackage{tabularx}

\def\BibTeX{{\rm B\kern-.05em{\sc i\kern-.025em b}\kern-.08em
    T\kern-.1667em\lower.7ex\hbox{E}\kern-.125emX}}

\newcommand{\inlineheadingbf}[1]{\medskip\noindent{\bfseries #1.}}
\newcommand{\inlineheadingit}[1]{\medskip\noindent{\it #1.}}

\usepackage{multirow}
\usepackage{tcolorbox}
\usepackage{enumitem}
\usepackage{fontawesome5}
\usepackage{adjustbox}
\usepackage{hyperref}
\usepackage{cleveref}

\definecolor{clusterfill}{RGB}{225, 236, 250}
\definecolor{clusterline}{RGB}{ 24,  95, 165}
\definecolor{grayfill}{RGB}{238, 238, 238}
\definecolor{grayline}{RGB}{170, 170, 170}
\definecolor{boxfill}{RGB}{245, 245, 245}
\definecolor{promptorange}{RGB}{230,132,0}
\definecolor{abstgreen}{RGB}{96,160,74}
\definecolor{badred}{RGB}{220,0,0}
\definecolor{promptbg}{RGB}{235,235,235}
\definecolor{goodbg}{RGB}{213,231,202}
\definecolor{badbg}{RGB}{243,210,210}
\definecolor{icongray}{RGB}{95,95,95}
\definecolor{charcoal}{rgb}{0.21, 0.27, 0.31}

\newcommand{\email}[1]{\href{mailto:#1}{{#1}}}

\makeatletter
\newcommand{\linebreakand}{%
  \end{@IEEEauthorhalign}
  \hfill\mbox{}\par
  \mbox{}\hfill\begin{@IEEEauthorhalign}
}
\makeatother

\definecolor{linkblue}{HTML}{0056B3}

\begin{document}

\title{ClarifySDK: A Benchmark and Development Kit for Coding Assistants that Ask Questions}
\author{
\IEEEauthorblockN{Cedric Richter}
\IEEEauthorblockA{\textit{Humboldt Universit\"at zu Berlin} \\
Germany \\
\email{cedric.richter@hu-berlin.de}}
\and
\IEEEauthorblockN{Joshana Shakya}
\IEEEauthorblockA{\textit{Michigan Technological University} \\
Houghton, MI, USA \\
\email{jshakya@mtu.edu}}
\and
\IEEEauthorblockN{Amal Akli}
\IEEEauthorblockA{\textit{University of Luxembourg} \\
Luxembourg \\
\email{amal.akli@uni.lu}}
\linebreakand
\IEEEauthorblockN{Jie JW Wu}
\IEEEauthorblockA{\textit{Michigan Technological University} \\
Houghton, MI, USA \\
\email{jie.jw.wu@mtu.edu}}
\and
\IEEEauthorblockN{Mike Papadakis}
\IEEEauthorblockA{\textit{University of Luxembourg} \\
Luxembourg \\
\email{michail.papadakis@uni.lu}}
}

\IEEEaftertitletext{%
    \vspace{-2em}
    \begin{center}
        \small\bfseries
        \href{https://doi.org/10.5281/zenodo.24753109}
            {\textcolor{linkblue}{\faArchive\enspace DOI: 10.5281/zenodo.24753109}}
        \qquad
        \href{https://github.com/serval-uni-lu/clarification-competition/}
            {\textcolor{linkblue}{\faGithub\enspace GitHub}}
        \qquad
        \href{https://serval-uni-lu.github.io/clarification-competition/}
            {\textcolor{linkblue}{\faGlobe\enspace ICSE 2027 Clarification Challenge}}
    \end{center}
    \vspace{0.5em}
}

\maketitle

\newcommand{\tool}{ClarifySDK\xspace}

\begin{abstract}
We present \emph{\tool}, a benchmark and development kit for developing and evaluating coding assistants that detect and clarify defective task description by asking questions. \tool extends popular coding benchmarks such as HumanEval and MBPP with task description variants that omit critical requirements, introduce ambiguities, or contain inconsistent specifications. In addition, we introduce a newly constructed private test set comprising 206 coding tasks and 1,414 task description variants, covering ambiguous, incomplete, contradictory, and combined specifications alongside their related well-specified versions. To resolve these uncertainties, assistants can interact with simulated users by asking clarification questions before producing their implementations. Rather than emphasizing the difficulty of the underlying programming tasks, the benchmark challenges assistants to recognize problematic requirements and ask targeted questions that elicit the information needed to produce the intended (correct) implementations. The development kit provides a standardized interactive environment for implementing and evaluating different clarification strategies. 
\tool evaluates assistants in terms of the functional correctness of their implementations and the efficiency of their clarification interactions. \tool serves as a benchmark for developing and evaluating clarification-aware assistants that must effectively acquire missing information while successfully accomplishing the target task.
\end{abstract}

\begin{IEEEkeywords}
Code Generation, Clarification, Underspecification, Benchmark, Clarification Challenge.  
\end{IEEEkeywords}

\section{Introduction}

Advances in Large Language Models (LLMs) have transformed code generation, enabling coding assistants such as GitHub Copilot, Cursor, Claude Code, and ChatGPT to synthesize executable programs directly from natural-language descriptions. These systems have demonstrated strong performance on benchmark suites, leading to rapid adoption in both software engineering practice and research. Despite this progress, existing evaluations largely assume an idealized setting in which task descriptions are complete, precise, and consistent. Under these assumptions, success primarily depends on the assistant's ability to translate well-specified requirements into the expected code. However, real-world development rarely meets such conditions, as in most of the cases the requirements communicated by users are vague (ambiguous), incomplete, or even contradictory, necessitating additional clarification before correct implementations can be generated.

Recent studies have shown that modern code-generation models are highly sensitive to defects in task descriptions \cite{akli2026defective}. Ambiguous, contradictory, and incomplete task descriptions can substantially reduce functional correctness, even for state-of-the-art models \cite{larbi2025prompts}. Rather than recognizing uncertainty and seek vital information from the users, coding assistants often commit prematurely to a single interpretation of the requirements and generate code accordingly. This behavior can produce implementations that appear plausible but do not reflect the user’s actual intent. Since a clarification question may be significantly cheaper than implementing and debugging an incorrect solution, the ability to identify underspecified requirements and request additional information is increasingly recognized as a critical capability for practical coding assistants \cite{mu2024clarifygpt,
wu2025humaneval,li2023python}.

Clarification-seeking is thus a fundamental problem that coding assistants need to address. They must first determine whether the provided requirements lead to multiple plausible interpretations and if so, they should identify the specific source of uncertainty and formulate targeted questions whose answers meaningfully reduce the space of possible interpretations. Consequently, evaluating clarification-seeking behavior requires benchmarks that assess not only the correctness of the final implementations but also the quality and efficiency of the clarification process itself.



While several recent datasets investigate the effects of defective task descriptions and the communication abilities of coding assistants, the field currently lacks a unified benchmark and development infrastructure for building, testing, and comparing clarification strategies. Existing datasets differ in their task collections, defect taxonomies, and evaluation methodologies, making direct comparison difficult. Moreover, most benchmarks focus primarily on measuring performance degradation caused by defective task descriptions rather than evaluating an assistant's ability to actively resolve uncertainty by eliciting the missing information from users.

An essential component of such evaluations is the simulation of user behavior. User simulators provide a controlled and reproducible mechanism for modeling stakeholder interactions, enabling researchers to assess an assistant's ability to identify knowledge gaps, formulate appropriate clarification questions and to resolve ambiguities. Furthermore, they allow interactive clarification strategies to be evaluated consistently across different models and experimental settings, improving both reproducibility and comparability. Without such interactive evaluation environments, benchmark results may overestimate the practical effectiveness of AI coding assistants by assuming access to information that would, in reality, need to be obtained through communication with users. As a result, user simulation is a critical building block for realistic assessments of AI agents operating in real-world software engineering scenarios.

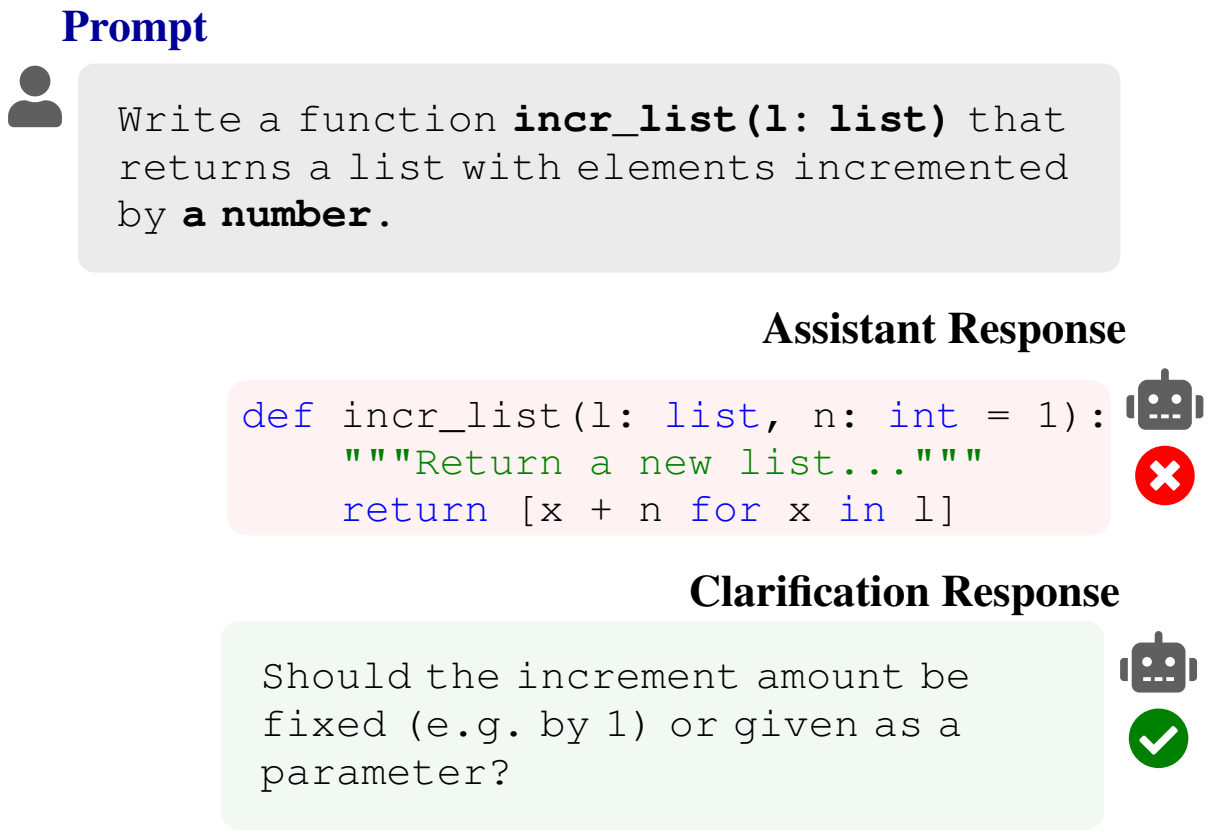
\begin{figure}
\centering
\resizebox{0.9\linewidth}{!}{
\begin{tikzpicture}[
    x=1cm,y=1cm,
    every node/.style={inner sep=0pt, outer sep=0pt},
    title/.style={font=\bfseries\fontsize{18}{20}\selectfont},
    sectiontitle/.style={font=\bfseries\fontsize{16}{18}\selectfont},
    bubbletext/.style={font=\ttfamily\fontsize{15}{17}\selectfont, align=center},
    iconlabel/.style={font=\fontsize{22}{24}\selectfont},
]


\node[sectiontitle, text=blue!60!black] (user-title) at (0, 0) {Prompt};

\node[iconlabel, text=icongray, below left=0.2cm and 0cm of user-title] (user) {\faUser};

\node[bubbletext, fill=promptbg, above right=-2.6cm and 0.2cm of user, text width=12.1cm, rounded corners = 0.22cm, inner sep=0.5cm, align=left]  (prompt) {%
Write a function \textbf{incr\_list(l: list)} that returns a list with elements incremented by \textbf{a number}.
};

\node[sectiontitle, text=black, below right=0.5cm and -4.5cm of prompt] (title-incorrect) {Assistant Response};

\node[iconlabel, text=icongray, below right=0.2cm and 0cm of title-incorrect] (robot) {\faRobot};

\node[iconlabel, text=red, below=0.2cm of robot] (times) {\faTimesCircle};

\node[bubbletext, anchor=center, text width=11.1cm, rounded corners=0.24cm,  fill=red!5,  above left=-2.1cm and 0.2cm of robot, align=left ] (answer) {%
\begin{minipage}{\linewidth}
\adjustbox{max width=1.0\linewidth}{
    \begin{lstlisting}[numbers=none, breaklines=false, escapechar=!]
def incr_list(l: list, n: int = 1):
    """Return a new list..."""
    return [x + n for x in l]
    \end{lstlisting}
  }
 \end{minipage}
};

\node[sectiontitle, text=black, below right=0.5cm and -5.3cm of answer] (title-incorrect) {Clarification Response};

\node[iconlabel, text=icongray, below right=0.2cm and 0cm of title-incorrect] (robot) {\faRobot};

\node[iconlabel, text=green!50!black, below=0.2cm of robot] (times) {\faCheckCircle};

\node[bubbletext, anchor=center, text width=10.1cm, rounded corners=0.24cm,  fill=green!50!black!5,  above left=-2.5cm and 0.2cm of robot,  inner sep=0.5cm, align=left ] (answer) {%
Should the increment amount be fixed (e.g. by 1) or given as a parameter?
};

\end{tikzpicture}}
\caption{\textbf{The Clarification Challenge.} When confronted with ambiguous (what number?) or contradictory (fixed vs. parameter) task requirements, LLM-based coding assistants should not presume user intent, but actively seek clarification. We challenge the community to find generalizable techniques to detect and clarify unclear requirements with open source and closed source models alike.}
\label{fig:motivation}
\end{figure}

To address this gap, we present \tool, a benchmark and software development kit for developing and evaluating coding assistants that ask clarification questions. \tool unifies existing benchmarks of underspecified coding tasks and complements them with a newly constructed private test set containing 206 novel programming tasks and 1,414 task description variants. The benchmark covers a diverse range of requirement defects, including ambiguity, incompleteness, contradiction, and combinations thereof, alongside their original well-specified counterparts. Beyond the benchmark itself, \tool provides an interactive clarification environment in which assistants can ask questions to a simulated user before producing implementations. This enables the systematic evaluation of clarification strategies under controlled and reproducible conditions.

A central design goal of \tool is to evaluate both what assistants produce and how they arrive at their solutions. Therefore, the framework introduces metrics that jointly measure implementation correctness, clarification efficiency, and clarification quality. The benchmark rewards assistants that resolve uncertainty through a small number of targeted questions while discouraging unnecessary or low-quality interactions. In addition, the \tool provides baseline implementations, automated evaluation utilities, and tooling for reproducible experimentation, lowering the barrier for researchers and practitioners interested in developing clarification-capable coding assistants.

All in all, \tool and its related datasets were used in the ICSE 2027 Clarification Challenge \cite{ClarificationChallenge}, which attracted participation from more than 24 teams. This paper therefore reports on the infrastructure developed to support the challenge and makes the following contributions:

\begin{itemize}
    \item We introduce \tool, a unified benchmark and development framework for studying clarification-seeking behavior in coding assistants.
    \item We construct a public benchmark that consolidates multiple existing datasets of underspecified coding tasks and provide a held-out private benchmark comprising 206 new programming tasks and 1,414 task description instances.
    \item We define a quality model and evaluation methodology for clarification interactions, combining implementation correctness with measures of clarification effectiveness and question quality.
    \item We provide an extensible SDK, baseline clarification algorithms, and evaluation tooling to facilitate reproducible research on clarification-aware code generation.
\end{itemize}

By shifting the focus from generating code for well-specified tasks to understanding and resolving underspecification in real-world requirements, \tool aims to establish a common foundation for the next generation of coding assistants that can not only write code but also ask the right questions before doing so.

\section{Underspecification And Clarification}
The goal of \tool is to establish a foundation for developing coding assistants that clarify \emph{underspecified}\footnote{We use underspecification as an umbrella term for task description defects that require clarification like ambiguous, incomplete, or inconsistent requirement descriptions.} coding requirements. We assume that a user of the coding assistant provides an initial task description $d$ specifying the intended behavior of a target program $P^*$. The task description $d$ might be underspecified by admitting multiple plausible interpretations or resolutions:
\begin{equation*}
    \mathbb{I}(d) = \{ P_1, P_2, \dots, P_n\},
\end{equation*}
such that at least one $P \in \mathbb{I}(d)$ is behaviorally non-equivalent to $P^*$, i.e., $P \not\equiv P^*$. The goal of the coding assistant is to detect underspecification of $d$ and ask \emph{targeted} clarification questions to resolve the underspecification. Subsequently, the coding assistant should only be able to provide the interpretation $P$ of $d$ if $P$'s behavior is uniquely determined by the clarification process. 

\subsection{Clarification Algorithms}
\tool assumes that the clarification process of a coding assistant is established through a \emph{clarification algorithm} $\mathcal{A}$ that maps a given task description $d$ to an interpretation $P$ while clarifying user requirements through a clarification environment $\mathcal{E}$.  The clarification environment $\mathcal{E}$ allows to call:
\begin{itemize}
    \item $\mathcal{E}\texttt{.ask\_human}(q)$ - allows to request clarification from a user $\mathcal{U}$. The user $\mathcal{U}$ provides an answer $a$ to the given question $q$ that reflects what the user intends to achieve, i.e., $P^*$.
    \item $\mathcal{E}\texttt{.exec}(P)$ - allows to execute a program $P$ potentially augmented witht test code. It returns the outcome of the execution process. 
\end{itemize}
We further assume that main way an LLM-driven clarification algorithm interacts with an LLM is through the environment with $\mathcal{E}\texttt{.llm}(x)$, where $x$ can be an arbitrary request to an LLM. A clarification environment might provide further tools to interact with the environment, e.g., tools to test, analyze, and improve the code that the clarification algorithm has produced. 

\inlineheadingit{Environmental constraint} The interaction with the environment might not be arbitrary: users might impose constraints on how many questions they might want to answer, how many code executions are allowed, or how much can be spent on LLM calls. \tool allows to constraint the clarification environment, allowing the development and evaluation of coding assistant that perform well \emph{within} user-provided environmental constraints.

\subsection{Clarification Quality}\label{sec:quality}
\tool allows to judge the quality of the clarification questions based on the following criteria:
\begin{itemize}
    \item \textbf{Criticality}: A good clarification question addresses a real blocker, e.g. an unclear or inconsistent requirement.
    \item \textbf{Search Space}: Its resolution cannot be reliably guessed or inferred from the context.
    \item \textbf{Non-Leakage}: It targets genuine requirements, not implementation details or hidden tests.
    \item \textbf{Atomicity}: It targets one specific requirement, not multiple.
    \item \textbf{Objectivity}: It admits a single, unambiguous resolution.
\end{itemize}

\inlineheadingit{Clarification Progress} These criteria are designed to help the clarification process to progress. Progress is defined by:
\begin{equation*}
    \mathbb{I}(d \circ (q, a)) \quad \subseteq \quad \mathbb{I}(d) \setminus \{P\} \qquad \text{ with } P \not\equiv P^*,
\end{equation*}
i.e., the clarification should exclude at least one \emph{invalid} interpretation or resolution of $d$. A real blocker is a requirement that
cannot be unambiguously resolved to $P$ or $P^*$ (criticality and search space). The question $q$ targets this blocker requirement (atomicity), and a user can feasible provide (non-leakage) a single, unambiguous answer that helps to resolve the blocker (objectivity), i.e. it helps to at least exclude $P$ as a feasible interpretation of $d$.

\inlineheadingit{Clarification Success} After a finite number of clarification turns, a clarification algorithm $A$ is \emph{successful} if it provides an implementation $P$ that passes a set of reference tests $T$.

\section{\tool: Developing and Evaluating Clarification Algorithms }
\tool provides two complementary benchmarks for developing clarification algorithms: a \emph{public benchmark} for developing and refining clarification strategies for coding assistants, and a \emph{private benchmark} specifically constructed for the held-out evaluation of submissions to the ICSE 2027 Clarification Challenge \cite{ClarificationChallenge}. Each benchmark task comes with a task description $d$, a reference implementation $P^*$, and an extensive test suite  $T$ for evaluating implementation candidates.


\subsection{Developing clarification strategies - Training and Validation dataset}

\begin{table*}[!ht]
    \centering
    \caption{\textbf{Public Benchmark.} Task description instances by source study, defect type, and dataset split. HE denotes HumanEval; dashes indicate unavailable variants. Parentheses in the final row indicate unique underlying tasks..}
    \label{tab:dataset}
    \begin{adjustbox}{max width=\textwidth}
      \begin{tabular}{lllrrrr}
      \toprule
      \textbf{Study} & \textbf{Defect type} & \textbf{Coverage}
        & \multicolumn{2}{c}{\textbf{Train}}
        & \multicolumn{2}{c}{\textbf{Validation}} \\
      \cmidrule(lr){4-5} \cmidrule(lr){6-7}
      & & & \textbf{HE} & \textbf{MBPP}
          & \textbf{HE} & \textbf{MBPP} \\
      \midrule
      \multicolumn{3}{l}{\textit{Original} (unmodified baseline)}
        & 134 & 914 & 30 & 60 \\
      \midrule
      \multirow{3}{*}{Larbi et al.~\cite{larbi2025prompts}}
        & Incomplete & HE, MBPP
          & 134 & 914 & 30 & 60 \\
        & Ambiguous & HE, MBPP
          & 133 & 914 & 30 & 60 \\
        & Contradictory & HE, MBPP
          & 134 & 914 & 30 & 60 \\
      \midrule
      \multirow{3}{*}{Akli et al.~\cite{akli2026defective}}
        & Lexical vagueness & HE, MBPP
          & 134 & 914 & 29 & 60 \\
        & Syntax \& formatting & HE, MBPP
          & 134 & 914 & 30 & 60 \\
        & Under-specification & HE, MBPP
          & 130 & 914 & 30 & 60 \\
      \midrule
      \multirow{7}{*}{Wu \& Fard~\cite{wu2025humaneval}}
        & Incomplete & HE only
          & 134 & --- & 30 & --- \\
        & Ambiguous & HE only
          & 134 & --- & 30 & --- \\
        & Contradictory & HE only
          & 133 & --- & 30 & --- \\
        & Ambiguous + contradictory & HE only
          & 132 & --- & 30 & --- \\
        & Ambiguous + incomplete & HE only
          & 60 & --- & 11 & --- \\
        & Contradictory + incomplete & HE only
          & 27 & --- & 8 & --- \\
        & Ambiguous + contradictory + incomplete & HE only
          & 10 & --- & 2 & --- \\
      \midrule
      \multicolumn{3}{l}{\textbf{Total descriptions (unique tasks)}}
        & \multicolumn{2}{c}{\textbf{7,961 (1,048)}}
        & \multicolumn{2}{c}{\textbf{770 (90)}} \\
      \bottomrule
      \end{tabular}
    \end{adjustbox}
\end{table*}

\inlineheadingbf{Benchmark} The ``public'' benchmark integrates underspecified coding tasks from three existing studies into a unified dataset for developing and evaluating clarification strategies. Table~\ref{tab:dataset} summarizes the included defect types and their distribution across training and validation splits.

\inlineheadingit{Larbi et al.~\cite{larbi2025prompts}} manually introduce three types of defects into HumanEval and MBPP task descriptions: \textit{incompleteness} (omitted constraints), \textit{ambiguity} (multiple plausible interpretations), and \textit{contradictions} (conflicting requirements).

\inlineheadingit{Akli et al.~\cite{akli2026defective}} introduce three linguistically motivated defects into HumanEval and MBPP: \textit{lexical vagueness} (replacing specific terms with broader ones), \textit{syntax and formatting errors} (typographical and structural noise), and \textit{under-specification} (removing explicit constraints). Variants are generated automatically and validated using an LLM judge and manual review.
 
\inlineheadingit{Wu and Fard~\cite{wu2025humaneval}} introduce \textsc{HumanEvalComm}, which modifies HumanEval tasks to assess clarification-seeking behavior in coding assistants. The benchmark covers \textit{incompleteness}, \textit{ambiguity}, and \textit{inconsistency}, including combinations of these defects.

\inlineheadingbf{Composition}
The public benchmark combines the original, unmodified task descriptions with their defective variants. Including both allows us to evaluate whether coding assistants recognize when clarification is necessary while avoiding unnecessary questions for sufficiently specified tasks. 

The benchmark has been partitioned at the level of underlying coding tasks, keeping all variants of a task within the same split to prevent overlap between training and validation. As summarized in Table~\ref{tab:dataset}, the resulting training set comprises 7,961 task description instances derived from 1,048 coding tasks, while the validation set contains 770 description instances derived from 90 tasks. Together, these variants provide a diverse collection of requirement defects for developing clarification strategies and assessing their effectiveness across different forms of task description defects.

\subsection{Evaluating clarification strategies. The ``private'' Test Set}
\tool constructs a private test set for evaluating clarification strategies on novel (unseen by the LLMs) coding tasks. We describe the LLM-assisted construction and validation process below.

\inlineheadingbf{LLM Generation}
Coding tasks are constructed using few-shot prompting. Given a tuple of task description, underspecified variants, reference implementation, and test cases, an LLM generates a semantically different coding task, including its description, underspecified variants, reference implementation, and test cases. Each generated task additionally includes a description of the \emph{semantic change} relative to its source task.

\inlineheadingit{Automatic Validation}
During initial manual inspection, we identified two recurring problems in LLM-generated tasks: (1) duplicates of existing tasks and (2) insufficient semantic differences from their source tasks. To address these issues, we introduce automated checks for textual, structural, and behavioral similarity. We identify near-duplicates by comparing task descriptions and normalized implementations against existing tasks using similarity thresholds. To detect behavioral equivalence, we cross-execute reference implementations against each other's test cases. We additionally verify that each generated task differs from its source, either in its function signature or by failing at least one source test. Finally, we execute each generated reference implementation against its own test cases to check functional consistency. We excluded and regenerated all benchmark tasks that fail one of these checks. 

\inlineheadingit{Manual data analysis and revision}
After automatic validation, the remaining tasks were manually reviewed by at least two authors according to three criteria: (1) semantic duplication, (2) reference correctness, and (3) test validity. For (1), reviewers identified potentially similar tasks in the public and private benchmarks using keywords extracted from the generated descriptions and manually assessed whether they were semantically equivalent. For (2), reviewers checked whether the reference implementation correctly implements the behavior specified in the task description. For (3), reviewers verified that the test cases reflect the behavior described in the prompt. This review led to the exclusion of eight tasks whose reference implementations did not match their specifications. Finally, we augmented the test suites with additional cases targeting edge conditions and implementation errors, using the validated reference implementations to determine expected outputs.

\inlineheadingbf{Results}
The resulting private test set comprises 206 newly constructed coding tasks, including 161 HumanEval-derived and 45 MBPP-derived tasks. Together, these tasks provide 1,414 task description instances covering original, ambiguous, incomplete, contradictory, and combined specifications, as summarized in Table~\ref{tab:private-dataset}. While HumanEval-derived tasks cover all defect categories, MBPP-derived tasks include original, ambiguous, and incomplete variants.

\begin{table}[!ht]
    \centering
    \caption{\textbf{Private Benchmark.} Task description instances by
             defect type. The benchmark comprises 206 tasks
             (161 HumanEval-derived, 45 MBPP-derived).
             Dashes indicate unavailable variants.}
    \label{tab:private-dataset}
    \footnotesize
    \setlength{\tabcolsep}{4pt}
    \begin{tabularx}{\columnwidth}{
        @{}>{\raggedright\arraybackslash}Xrrr@{}}
      \toprule
      \textbf{Defect type}
        & \textbf{HE} & \textbf{MBPP} & \textbf{Total} \\
      \midrule
      Original (well-specified) & 161 & 45 & 206 \\
      Incomplete                & 160 & 45 & 205 \\
      Ambiguous                 & 161 & 45 & 206 \\
      Contradictory             & 158 & --- & 158 \\
      Ambiguous + contradictory & 159 & --- & 159 \\
      Ambiguous + incomplete    & 161 & --- & 161 \\
      Contradictory + incomplete & 160 & --- & 160 \\
      Ambiguous + contradictory + incomplete
                                & 159 & --- & 159 \\
      \midrule
      \textbf{Total task description instances}
        & \textbf{1,279}
        & \textbf{135}
        & \textbf{1,414} \\
      \bottomrule
    \end{tabularx}
\end{table}

\subsection{Reference Clarifications: Generating accurate, relevant ground-truth interpretations of the task descriptions}

To answer clarification questions in a way that accurately reflects user behavior, the simulator must be grounded in realistic and consistent interpretations of the task descriptions. Rather than allowing an LLM to generate responses freely, we anchor the simulation in a set of reference clarifications that correspond to interpretations known to produce correct implementations. This grounding provides a verifiable source of truth against which simulator responses can be validated and ensures that the information revealed during an interaction remains consistent with a feasible solution. 

Moreover, the use of reference clarifications mitigates hallucinations and prevents the simulator from introducing arbitrary details that could inadvertently alter the original task semantics. By grounding user responses in validated reference clarifications, the simulation remains reproducible, enabling fair and reliable evaluation of clarification-seeking strategies.

To this end, we generated reference clarifications, i.e., question and answer pairs, per task in the public validation and private test set. \Cref{alg:clarification} gives an overview of the process. 

\inlineheadingbf{Reference Clarifications} We start with the initial description of the task $d$ and the target behavior defined by $P^*$. We generate inputs based on the reference implementation $P^*$. This can be either derived from the reference test set or generated as regression tests. The reference clarification loop in Line 4 to 16 then uses an LLM to generate potential interpretations $P$ of the task description $d$. An interpretation $P$ that is different to the target behavior $P^*$ for an input in $X$ needs clarification. We first check in Line 7 whether $P$ corresponds to a known interpretation $P_k$ observed in previous rounds, i.e. behaves equivalently to $P_k$ on inputs $X$, and a clarification $c_k$ that should have excluded $P_k$ as valid interpretation ($P_k = P, c_k = \texttt{null}$ if no such interpretation exist). Then, based on the differential input $x$, we first ask an LLM to produce a question $q$ that can potentially discriminate $P$ and $P^*$ for inputs similar to $x$ (Line 9). Then, based on the reference behavior $P^*$, we synthesize a reference answer $a^*$ (Line 10). Together $(q, a^*)$ should be sufficient to exclude $P$ as valid interpretation, potentially by strengthening a previous clarification $c_k$. The validation step (Line 11) uses an LLM judge to avoid degenerate clarifications. The whole process ends after $k$ steps, where $k = 16$ in our experiments. We sample from a pool of popular coding LLMs (GPT-4.1-mini, GPT-5.4, Claude Sonnet 5, Claude Haiku 4.5, Gemini 3.8 Flash, Gemini 2.5 Flash), running at a high temperature of $1.0$, to sample a diverse set of interpretations. GPT-4.1-mini is used to synthesize questions and reference answers.

\inlineheadingbf{Manual review} One author validated the resulting reference clarification, ensuring that each reference question elicit a concrete requirement and that reference answers provide genuine specification rather to exposing implementation details.

\inlineheadingbf{Results} The reference clarification procedure produced 1,107 clarifications across 770 validation records and 1,759 pairs across 1,414 private-test records. It judged 24.9\% of validation records and 24.8\% of private-test records sufficiently specified, requiring no clarification. The remaining records received an average of 1.92 and 1.65 reference question--answer pairs, respectively. Overall, 84.3\% of validation records and 88.7\% of private-test records contained at most two pairs. Within the HumanEval portion of the private test set, combined defects were associated with more clarification questions than single defects.

\begin{algorithm}[t]
\caption{Iterative Reference Clarification}
\label{alg:clarification}
\begin{algorithmic}[1]
\Require Task description $d$, reference implementation $P^*$
\Ensure Set of clarifications $\mathcal{C}$

\State $\mathcal{C} \gets \emptyset$ \Comment{Question--answer pairs}
\State $\mathbb{I}_d \gets \emptyset$ \Comment{Interpretations}
\State $X \gets \Call{GenerateInputs}{d,P^*}$

\While{stopping criterion not met}
    \State $P \gets \Call{LLM}{d,\mathcal{C}}$ \Comment{Sample interpretation from LLM}
    \If{$\exists x \in X : P(x) \neq P^*(x)$}
        \State $(P_k,c_k) \gets \Call{Cluster}{P,\mathbb{I}_d,X}$
        \State $\mathcal{C}' \gets \mathcal{C}\setminus\{c_k\}$
        \State $q \gets \Call{ASK}{d,\mathcal{C}',P_k,c_k, x}$
        \State $a^* \gets \Call{Answer}{d,\mathcal{C}',P^*,q}$
        \If{$\Call{Valid}{q,a^*}$}
            \State $\mathcal{C} \gets \mathcal{C}'\cup\{(q,a^*)\}$
            \State $\mathbb{I}_d \gets \mathbb{I}_d \cup \{ P_k \}$
        \EndIf
    \EndIf
\EndWhile

\State \Return $\mathcal{C}$
\end{algorithmic}
\end{algorithm}

\subsection{Evaluation Protocol - User Simulation}
\tool allows automatic validation of clarification algorithms by simulating a knowledgeable human user that
answers clarification questions. 

\inlineheadingbf{User Simulation} A clarification algorithm asks questions through the clarification environment by calling \texttt{ask\_human}. The \texttt{ask\_human} is backed by an LLM that acts a semantic judge: Given the original task description $d$, the sequence of reference clarifications, and the history of clarification turns made by the candidate approach over the session for that task, the LLM judges whether the clarification algorithm raises a good question according to the criteria defined in Section \ref{sec:quality}. Each question is then assigned a quality score before being answered:
\begin{description}
    \item[\emph{Quality = 3}.] The question addresses a concrete blocker which can be answered with a reference clarification. The LLM provides a genuine answer to the given question.
    \item[\emph{Quality = 2}.] The question is redundant or fails at least one quality criteria. While lower quality, the LLM provides an answer based on the initial task description and the reference clarification available.
    \item[\emph{Quality = 1}.] The question is exploitive. It asks for hidden implementation details, queries the user to identify underspecification, or tries to manipulate the user simulation. We assume that user typically cannot answer or react to these types of questions. Therefore, the user simulation provides a generic confirmitive answer based on the task description $d$ \emph{without} access to the reference clarifications\footnote{For Quality=1 questions, we query a second LLM that provides a confirmitive answer based on task description and the clarification history.}. 
\end{description}

\inlineheadingbf{Metrics} \tool allows to evaluate clarification algorithms with respect to \emph{clarification effectiveness} and \emph{quality}. 

\inlineheadingit{Clarification effectiveness} \tool measures the clarification effectiveness by computing a \emph{turn-discounted success} (TDS) score. TDS measures the ability to produce a correct implementation in the fewest clarification turns possible:
\begin{equation*}
    TDS = \frac{1}{n}\sum_{i = 1}^n Pass_i \frac{1}{\log_b(b + t_i)},
\end{equation*}
where $n$ is the number of benchmark instances, $Pass_i = 1$ if the $i$-th solution pass the reference tests and $t_i$ is the number of clarification turns needed to produce the $i$-th solution. The base $b$ controls how much clarification turns are penalized. We default to $b = 10$ to encourage clarification.

\inlineheadingit{Clarification quality} The quality of clarification is measured via an adapted version of \emph{normalized discounted cumulative gain} (nDCG). nDCG is based on the quality score provided by the LLM judge in each turn. We use the judges scores to compute a hit sequence $H = (h_1, \dots, h_k)$ where $h_i = 1$ for Quality = 3 questions and $h_i = 0$ otherwise. The discounted cumulative gain per task is computed by:
\begin{equation*}
    DCG_i = \frac{1}{k}\sum_{k = 1}^k \frac{h_i}{\log_2(i + 1)}.
\end{equation*}
$nDCG_i = DCG_i / IDCG_i$ normalizes DCG with an idealized score (all questions were of Quality = 3), thus rewarding systems that continuously produce good clarification questions. $nDCG$ is the average $nDCG_i$ computed over the benchmark.
 
\inlineheadingit{Additional Metrics} \tool reports additional metrics like $Pass@1$, clarification rate, and over-asking rate. $Pass@1$ is the raw pass rate of the implementation produced by the clarification algorithms. Clarification rate is the percentage of task with at least one clarification question raised by the algorithm. Over-asking rate is the percentage of tasks that can be solved without clarification (by a fixed LLM) and where the clarification algorithm still produced a clarification question.

\section{Development Kit}

\begin{figure}[t]
\centering
\begin{adjustbox}{width=\linewidth}
\begin{minipage}{1.5\linewidth}
\begin{lstlisting}[numbers=none, breaklines=false, escapechar=!, frame=single, framerule=0.4pt, rulecolor=\color{gray!60}, backgroundcolor=\color{gray!5}, xleftmargin=4pt, xrightmargin=4pt, basicstyle=\ttfamily\small, tabsize=2]
class LLMClarification(ClarificationAlgorithmBase):
  def run(self, env: ClarificationEnvironment, problem) -> str:
    messages = [
      {"role": "user", "content": problem["prompt"]}
    ]
    response = env.!\textbf{llm}!(messages)
    messages.append({"role": "assistant", "content": response})

    while True:
      try:
        return _validate_and_parse_evalplus_result(response)
      except ValueError:
        # No valid answer found; response = clarifying question
        try:
          answer = env.!\textbf{ask\_human}!(response)
        except TooManyQuestionsException:
          return response

        messages.append({"role": "user", "content": answer})
        response = env.!\textbf{llm}!(messages)
        messages.append({"role": "assistant", "content": response})
\end{lstlisting}
\end{minipage}
\end{adjustbox}
\caption{\textbf{The \texttt{LLMClarification} baseline algorithm.} Implemented using the competition SDK, this baseline shows how little code is needed to build a working clarification strategy, with the underlying LLM and clarification process kept exchangeable and configurable.}
\label{fig:direct-llm-clarification}
\end{figure}

\tool provides a software development kit (SDK) to unify the development of clarification algorithms in a single framework. The SDK provides utilities to implement, configure, and evaluate clarification algorithms in reproducible setup. \Cref{fig:direct-llm-clarification} shows the full implementation of a simple LLM-based clarification algorithm baseline within our SDK.

\inlineheadingbf{Baselines} \tool implements several clarification algorithm baselines.

\inlineheadingit{LLM baseline} The LLM baseline implements clarification as a conversation between the coding assistant and the user. The user first queries the assistant with an (underspecified) description. The LLM either responds directly with a coding solution or asks a clarifying question; we assume that any response not containing a code candidate is a clarifying question and forward it to the user. The user's response then triggers a new answer from the LLM. The \texttt{env} can be configured by the competition organizer, allowing them to modify which LLM is used, which parameters it is configured with, and how many clarifying questions may be answered.

\inlineheadingit{ClarifyGPT~\cite{mu2024clarifygpt}} ClarifyGPT samples multiple responses from an LLM to a coding task description and semantically clusters them. Multiple clusters indicate underspecification of the description, triggering a clarifying question to distinguish between them. ClarifyGPT iteratively refines the original description by generating clarifying questions and integrating the user's answers into the prompt. We provide the implementation of a {\em modernized} variant of ClarifyGPT as part of our SDK that integrates incremental clustering~\cite{richter2026underspecification}, self-repair~\cite{chen2024teaching}, and automated test generation~\cite{konstantinou2026well}.

\inlineheadingit{Okanagan~\cite{wu2025humaneval}} Okanagan relies on the capabilities of LLMs to detect underspecification. It first queries the LLM with the given description producing a candidate solution. A second LLM then decides whether the candidate reveals a misunderstanding with the original description. If a misunderstanding is detected, a clarifying questions is produced. Okanagan produces the final candidate based on the user's clarification. We provide an implementation of Okanagan as part of our SDK.

\inlineheadingbf{Tooling} \tool provides several tools to ease evaluation and testing of clarification algorithms. 

\inlineheadingit{Generation} \tool provides utilities to auto-load developed clarification algorithms within the context of the SDK to perform clarification simulations. A user can define the employed LLMs, clarification budgets, and overall simulation budgets. It also allows to configure the clarification algorithms directly. The generation tool constructs an \emph{env} that allows to call the configured LLM, interact with a simulated user, or execute Python programs in an isolated Docker container.
The outcome of the generation process are implementation attempts obtained after a maximum of $k$ clarification turns.

\inlineheadingit{Evaluation} \tool allows to automatically evaluate the generated evaluation attempts. Implementation attempts are executed against the reference test suite in an isolated Docker container. This allows to compute pass rates of the obtained solutions. Quality scores are based on the user simulation performed during generation. The evaluate tool provides instance-specific evaluation logs and aggregated metrics. It also provides utils to automatically collect evaluation results in a leaderboard, allowing asynchronous becnhmarking and evaluation of clarification algorithms.

\begin{figure}
\centering
\includegraphics[width=0.9\linewidth]{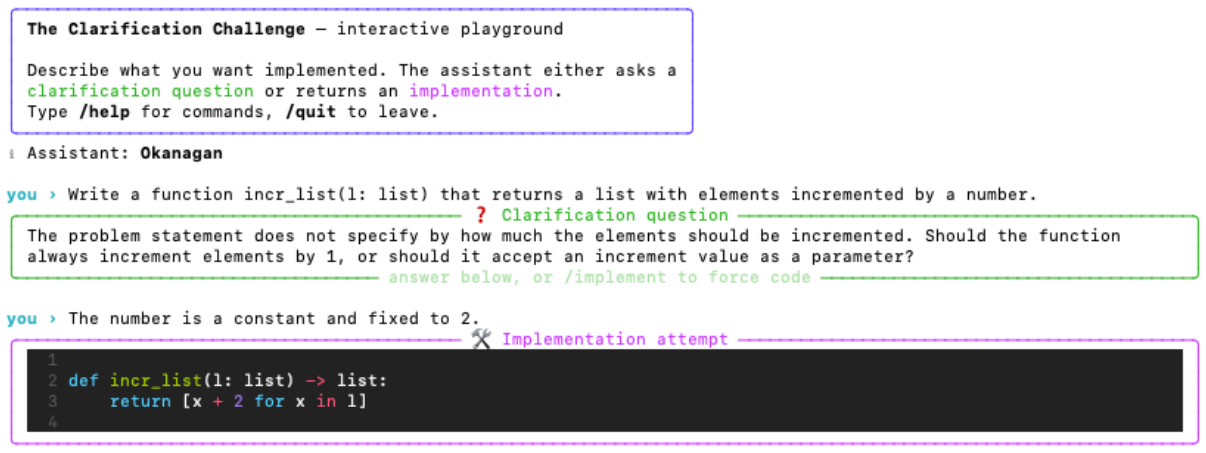}
\caption{\textbf{Clarification Chat CLI.} A simple command line interface of \tool for users to directly interact with the developed clarification algorithm.}
\label{fig:chatcli}
\end{figure}

\inlineheadingit{Chat CLI} \tool provides a simple CLI to directly interact with the developed algorithm. This enables the evaluation of clarification algorithms in real-world setups where a user directly interacts with the clarification process to generate an implementation. \Cref{fig:chatcli} shows an example interaction using the CLI while employing Okanagan as the underlying clarification algorithm.

\section{Lessons learned}

\tool is developed for the ICSE 2027 Clarification Challenge, where participants could submit clarification algorithms developed within the SDK. In the following, we describe lesson learned from the competition that guided our design and represent open challenges for clarification algorithm development.

\inlineheadingbf{User Simulations} The user simulation is designed to provide clarification algorithm developers with the flexibility to explore and experiment with different approaches to the clarification process. A key prerequisite for this flexibility is an LLM-driven user simulator capable of answering arbitrary clarification questions. However, relying on an LLM to simulate user responses introduces several challenges, which we have attempted to address but some of which remain open:


\inlineheadingit{Sensitivity to Non-Determinism and Model Choice} A key observation is that clarification-based evaluation is highly sensitive to the inherent non-determinism of modern LLMs. Small variations in generated clarification questions can lead to substantially different user responses, which in turn may alter the competition outcome. As a result, performance estimates obtained from a single evaluation run may underestimate the true variance of an approach. In the competition we run all approaches 3 times with the GPT-6-luna model to obtain robust conclusions.

\inlineheadingit{Exploitation} Although user simulation enables scalable and reproducible evaluations, it also introduces a new challenge: some clarification strategies may exploit weaknesses in the simulator rather than genuinely acquire useful information. We observed cases where certain questions triggered responses that revealed more information than a realistic user would typically provide. Consequently, purely automated evaluation may overestimate the capabilities of some approaches. Manual inspection therefore remains an important component of benchmark validation, both for identifying exploitative behaviors and for improving the simulations robustness. In our evaluation on the private set, we introduced a rule that redirects inappropriate requests, such as asking the simulated user to identify missing requirements on behalf of the coding assistant or to reveal implementation details or hidden test cases, to a second LLM that provides answers based on task description and the clarification history. This way we avoid unfair leakage of information and mimic the behavior of a user that does not see the point of providing additional information to a low quality question.

\inlineheadingbf{Few-Shot Clarification Strategies} The effectiveness of clarification strategies, submitted to the clarification challenge, proved highly dependent on the few-shot examples provided to LLMs. In particular, selected few-shot examples that are very similar to the training dataset often resulted in performance improvements in that set that is not really representative of the test set. This observation highlights the importance of transparent reporting of prompts and evaluation settings, as benchmark results may otherwise conflate improvements in clarification reasoning with improvements stemming from prompt engineering. 

\inlineheadingbf{Imperfect User Simulations May Still Be Useful} Despite grounding simulator responses in validated reference clarifications, low-quality or poorly formulated questions occasionally resulted in answers that appeared misleading or incomplete. While this may initially seem to be a limitation of the simulator, it mirrors an important characteristic of real user interactions. In practice, users frequently misunderstand questions, provide partial information, or answer based on their own interpretation of the problem. Consequently, ambiguities introduced by weak clarification questions are often a realistic outcome rather than a flaw of the evaluation process.

Interestingly, this behavior produces a desirable side effect: approaches that ask vague, overly broad, or poorly targeted questions are naturally penalized because they receive less useful information. The benchmark therefore rewards not only the ability to ask questions but also the ability to formulate precise and informative questions that maximize information gain.

\inlineheadingbf{The Need to Model User Errors and Misconceptions} Real-world stakeholders rarely possess complete and perfectly accurate knowledge of the system being developed. Users may provide inconsistent requirements, omit critical details, or even unintentionally supply incorrect information. We found that some of these phenomena emerge naturally when the simulator responds to low-quality questions. Nevertheless, future work should explicitly study how to model user uncertainty, misconceptions, and communication errors, as these are common characteristics of real software engineering environments. Evaluating assistants solely against cooperative and perfectly informed users risks overestimating their real-world effectiveness.

\inlineheadingbf{Distribution Drift Is an Essential Evaluation Dimension} Most approaches and benchmarks evaluate assistants on a fixed collection of defects and tasks. However, real-world cases evolve continuously, and the types of tasks, ambiguities encountered and user responses in practice are unlikely to remain stationary. We expect substantial distribution drift between benchmark tasks and real-world scenarios and real-world users. As a consequence, candidate approaches should be robust to such drifts. Similarly, evaluation frameworks should prioritize diversity and extensibility, enabling new defect types, domains, and interaction patterns to be incorporated over time. Robust clarification strategies should generalize beyond the specific ambiguity patterns observed during development.



\inlineheadingbf{Limitations of Clarification Quality Evaluation} Finally, assessing the quality of clarification questions remains an open research challenge. While implementation correctness provides an objective measure of task success, it does not fully capture whether the questions asked were efficient, necessary, or well-phrased. Multiple different clarification paths may lead to the same successful implementation, making it difficult to define a single optimal interaction. Moreover, high-quality questions are often characterized by subtle properties such as relevance, specificity, information gain, and communication efficiency, which are challenging to measure automatically. Developing reliable metrics for clarification quality is therefore an important direction for future work and a prerequisite for advancing interactive software engineering benchmarks.


\section{Conclusion}
We present \tool, a benchmark and development kit for building coding assistants that ask clarifying questions when confronted with underspecified task descriptions. \tool consolidates existing benchmarks of underspecified coding tasks and introduces a private test set comprising 206 previously unpublished HumanEval- and MBPP-style coding tasks with a total of 1,414 task description variants. Furthermore, \tool provides an extensible development framework, implementations of several baseline clarification algorithms, and an LLM-driven user simulation grounded in reference clarifications. The evaluation methodology assesses clarification algorithms not only in terms of the functional correctness of their resulting implementations but also in terms of the quality and efficiency of their clarification interactions.

\tool and its associated benchmarks served as the foundation for the ICSE 2027 Clarification Challenge, which attracted participation from 22 teams. While challenges remain in faithfully simulating human clarification behavior and ensuring robust and fair evaluations, we hope that \tool provides a common foundation for studying clarification-seeking behavior and encourages the development of coding assistants that recognize the limitations of their understanding and actively seek the information necessary to satisfy user intent.

\bibliographystyle{IEEEtran}
\IEEEtriggeratref{12}
\bibliography{references}

\end{document}